# Counting repetitions in continuous strength workouts from one inertial sensor

Evaluating Heavymatic against neural, signal-processing and dataset baselines across seven public evaluation cohorts

**Dimitri Werwein** · nited.AI

**Abstract.** A workout log can report plausible repetition counts while omitting sets or inventing exercise during rest. We evaluate **Heavymatic**—a strictly local, offline two-stage inertial recognition system using one wrist or forearm sensor—against trivial, classical, matched deep neural sequence (Dilated-TCN+BiGRU) and published dataset baselines across seven public evaluation cohorts (six datasets) totaling 4,560 countable sets from 215 weight-unseen participants (plus a 53-clip personal sanity set, 4,613 sets total): MM-Fit, two participant-disjoint RecoFit splits, BigThree100, Soro CrossFit, accelerometer-only uLift and a zero-touch frozen hold-out (VU Amsterdam Barbell). Using one unified default entry point, Heavymatic outperforms a matched 3-seed raw-waveform 1D-CNN+BiGRU counter with strictly positive participant-clustered 95% CIs on every 6-axis public cohort on default detected or external windows (+4.5 to +37.7 pp within one). Separating retrospective post-diagnostic refinement from frozen transfer, Heavymatic beats the original uLift counter on identical accelerometer-only windows after refinement (93.7% vs. 90.0% ±1; 84.6% vs. 51.3% exact; 87.6% / 79.1% frozen first-touch), and on the untouched 12.5 Hz VU Barbell hold-out frozen Heavymatic achieves 81.8% ±1 (vs. 44.2% neural, 41.6% boosted regression, 87.0% RecoFit-style peaks). Yet unattended complete-session pass rates remain low across **all** continuous paradigms—8/37 for Heavymatic and 7/37 for a matched BiGRU-TCN segmenter on 6-axis sessions, and 0/158 for both Heavymatic and our replay of the published uLift pipeline on accelerometer-only sessions—establishing full-session boundary and pause fidelity, not isolated counting, as the primary unsolved frontier.

## 1 Research questions: what makes a workout log correct?

An athlete can accept “nine” for ten repetitions and still reject a log that merges two sets across a water break or invents sets during rest. Conversely, a system can locate every set in a prescribed ten-repetition circuit and score high counting accuracy simply by guessing ten. We address three empirical questions:

- **RQ1 (Unattended full-workout logging):** How often does a single wrist or forearm IMU preserve every set, emit zero extras, retain every inter-set gap and count accurately across complete continuous workouts—compared against an energy-threshold control, a matched deep neural temporal segmenter (BiGRU-TCN) and the original published uLift end-to-end pipeline?
- **RQ2 (Counting beyond shortcuts and competing counters):** On identical intervals across variable-count public corpora, how does Heavymatic compare against constant-count, cadence, linear, boosted-tree, signal-processing (RecoFit-style, LEAN-style), matched neural sequence (1D-CNN+BiGRU) and published dataset methods—strictly separating blind first-touch transfer, post-diagnostic refinement and a zero-touch frozen hold-out?
- **RQ3 (Component contributions, error sources and sensing limits):** How much performance comes from Viterbi decoding, learned merge/verify, boundary refinement, gyroscope availability, accelerometer-only modeling and dropout-gap tolerance—and what residual error modes persist?

Inputs are three-axis acceleration and angular velocity from one wrist or forearm (or acceleration alone on uLift). Outputs are set intervals and integer counts. Reference intervals for static holds and other uncounted activities still test segmentation. This report scopes its evaluation strictly to offline, class-agnostic set segmentation and repetition counting on completed recordings; live rest-timer latency, exercise recognition, load estimation and form quality are outside the evaluated scope. Section 7 positions these findings within wearable HAR literature and discusses commercial watch comparability.

# 2 Benchmarks and data provenance

| Cohort | Sensor | People | Files | Intervals | Counted | Rep range (med.) |
|---|---|---|---|---|---|---|
| MM-Fit [2] | Wrist 6-ax | 4 | 5 | 139 | 139 | 9–12 (10) |
| RecoFit A [1] | Arm 6-ax | 18 | 22 | 310 | 223 | 1–100 (18) |
| RecoFit B [1] | Arm 6-ax | 5 | 10 | 161 | 112 | 1–60 (16) |
| BigThree100 [13] | Wrist 6-ax | 98 | 1,169 | 1,169 | 1,169 | 3–41 (20) |
| Soro Fixed [10] | Wrist 6-ax | 50 | 446 | 446 | 446 | 2–31 (12) |
| uLift [6] | Wrist Acc | 35 | 158 | 2,394 | 2,394 | 1–20 (10) |
| VU Barbell† [15] | Wrist 12.5/25 Hz | 5 | 77 | 77 | 77 | 5 or 10 (5) |
| Personal clips∗ | Wrist 25 Hz | 1 | 53 | 53 | 53 | 6–21 (12) |

**Table 1.** Evaluation cohorts spanning 4,560 countable sets (4,696 intervals) across 215 weight-unseen participants in seven public evaluation cohorts (six datasets), plus ∗53 single-set personal sanity clips (4,613 sets total). †VU Amsterdam MetaMotion Barbell (`heavy = 5`, `medium = 10` protocol-nominal targets; 12.5 Hz acc / 25 Hz gyr) was downloaded and evaluated **once** on completely frozen `v2.5.1` (`fcd76c90`) with zero edits. Continuous full-workout evaluation covers 37 6-axis sessions (MM-Fit, RecoFit A/B) and 158 accelerometer-only sessions (uLift). RecoFit A (18 subj.) and B (5 subj.) are participant-disjoint evaluation splits held out from the 71 RecoFit training participants.

All learned model weights in Heavymatic—and in every trained baseline below (Ridge, Boosted regression, BiGRU-TCN segmenter and 1D-CNN+BiGRU counter)—were trained strictly on ten MM-Fit training workouts (`w01–04, 06–08, 16–18`; 301 counted sets from five people) and 89 RecoFit training visits (960 counted sets from 71 people), with MM-Fit `w14, 15, 19` used for validation [1, 2]. Heavymatic training augmentation included padded windows, out-of-fold proposed intervals and camera-pose-marked MM-Fit subsequences; inference uses inertial signals alone. Neither BigThree100, Soro CrossFit, uLift, VU Barbell nor personal clips supplied any training weights. Because error analysis on BigThree100, Soro Fixed, uLift and personal clips informed post-diagnostic multi-regime inference rules and Bluetooth dropout tolerance, those three external corpora are reported as **retrospective, participant-disjoint evaluations** with both blind **First-touch** (`v2.4`) and **Refined** (`v2.5.1`) scores shown side by side (Table 4, Figure 5), while **VU Barbell** serves as a **zero-touch frozen hold-out** evaluated once on unmodified `v2.5.1` (Supplementary Methods S4).

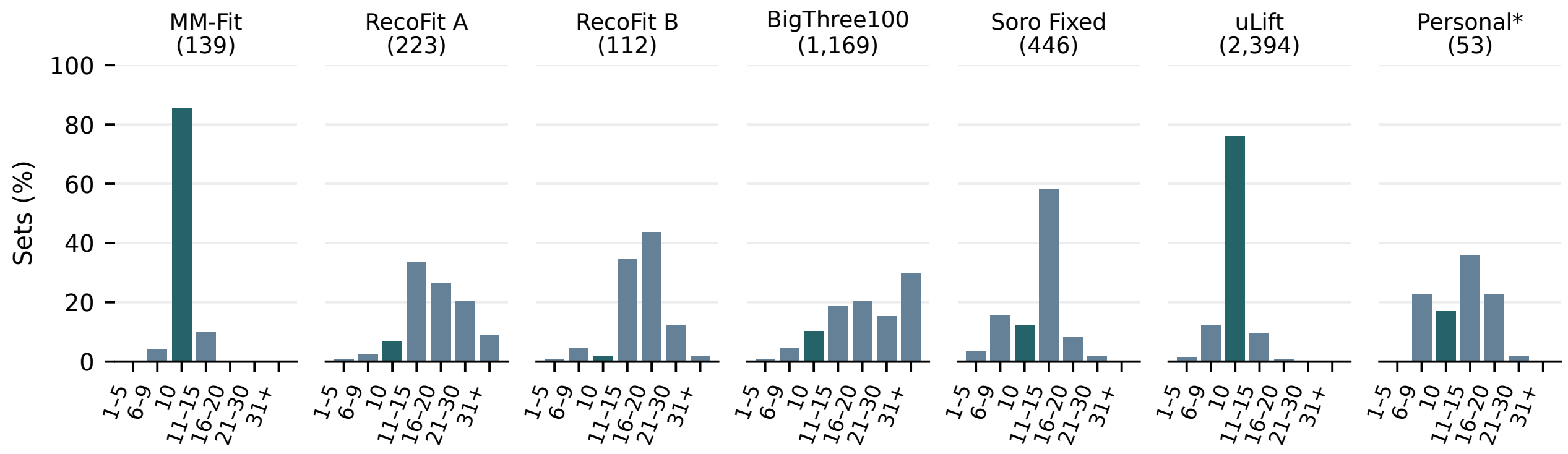

**Figure 1.** Reference count distributions across the primary and retrospective external corpora plus the personal sanity set (∗). Exactly ten dominates MM-Fit (and 75.9% of uLift), whereas RecoFit A/B, BigThree100 (10.4% ten), Soro Fixed (12.1% ten), Personal clips and VU Barbell (44 five-rep, 33 ten-rep sets) span variable counts.

# 3 System architecture, neural baselines and scoring

**Two-stage offline pipeline.** Sensors are resampled onto a uniform 50 Hz grid (upsampling 12.5–25 Hz streams) with explicit dropout validity masking (0.25 s tolerance for 6-axis streams; 1.50 s for accelerometer-only Bluetooth streams). In **Stage 1 (set segmentation)**, 0.5 s sliding windows extract orientation-invariant movement energy, orientation change and periodicity features. Gradient-boosted decision trees estimate multi-class activity probabilities twice per second (background, walking, dynamic bilateral/unilateral sets, static holds and planted-wrist floor work); a companion accelerometer-only Stage 1 model trained strictly on the same MM-Fit/RecoFit training split handles streams without gyroscopes. Short- and long-range temporal contexts feed a two-state Viterbi decoder with transition penalties, followed by learned fragment merging, interval verification, cooldown-tail trimming and local rhythm-based boundary snapping. Both sides of each candidate boundary are available offline.

**Stage 2 (repetition counting).** Inside each set, Heavymatic combines peak extrema, angular movement, autocorrelation period and active-core duration into a multi-detector cycle estimate. A classifier estimates whether the dominant wrist cycle represents a half, single or double counting unit under training conventions, and an ensemble of boosted rankers scores integer candidates across the supported count range. For pre-segmented single-set clips, post-diagnostic multi-regime landmarking addresses non-training domains (Supplementary Methods S4). No exercise name, target count or per-user enrollment is supplied at inference. Trained weights and exact thresholds remain proprietary; Section 6 isolates every coarse Stage 1 and Stage 2 component without exposing proprietary formulas. All main-text tables and figures use the **single unified default entry point** (Supplementary Methods S1–S2 record the archived sharp-tail proposal variant).

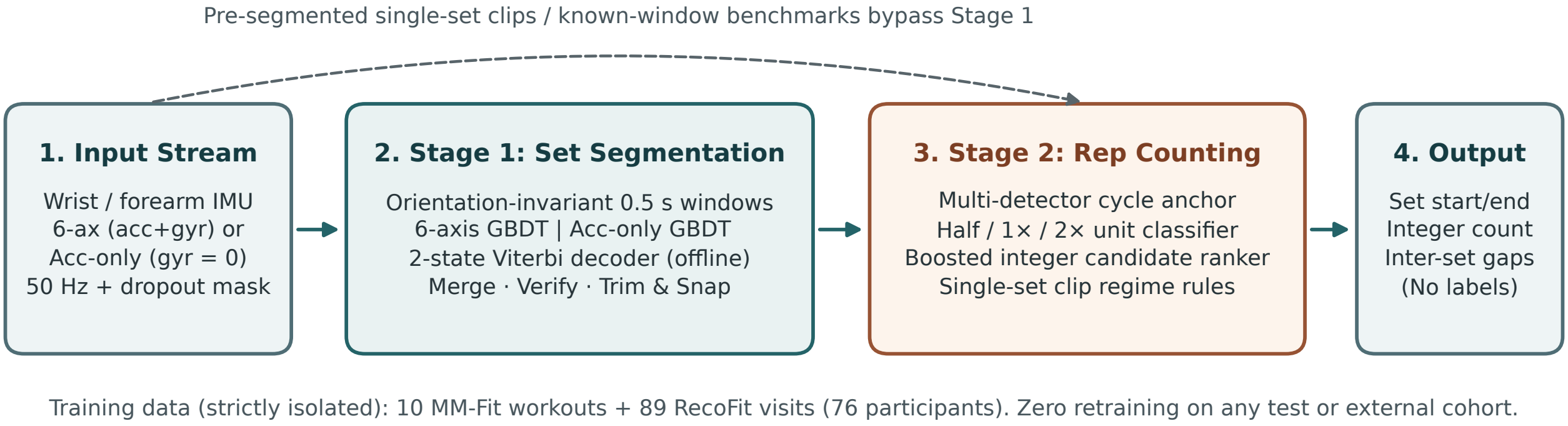

**Figure 2.** Two-stage offline architecture of Heavymatic. Continuous sessions traverse Stage 1 (6-axis or Acc-only GBDT + Viterbi + boundary refinement) before Stage 2 counting; pre-segmented single-set clips and known-window benchmarks enter Stage 2 directly.

**Matched deep neural sequence baselines.** To benchmark against modern sequence architectures on the exact same 10 MM-Fit + 89 RecoFit training split (validation: `w14, 15, 19`, strictly weight-disjoint from all evaluation cohorts), we trained two PyTorch baselines on GPU (Supplementary Methods S4.6): (1) a **Dilated-1DCNN + 2-layer BiGRU** temporal segmenter (`128` hidden units) over the exact same 2 Hz frame sequences with validation-tuned decoding, paired with Heavymatic Stage 2 counting for full-workout evaluation; and (2) a **3-seed Multi-Scale 1D-CNN + 2-layer BiGRU** raw-waveform repetition counter trained directly on 6-axis + magnitude waveforms (16 Hz / 64 s + duration scalar, random 3D orientation rotation and amplitude augmentation) across the 1,261 real training sets.

**Matching, workout pass and uncertainty.** Intervals are evaluated on a 30 Hz grid using greedy one-to-one matching requiring inclusive temporal IoU strictly above 0.5. Unmatched predictions count as extras; missed countable references fail exact and within-one accuracy. MAE and MAPE are reported over matched countable sets (and over all sets under oracle boundaries). A **clean gap** requires consecutively matched neighboring references with a shared empty gap and no intervening extra; an empty gap between touching references is an invented pause. A **complete workout pass** requires every reference interval, zero extras, all reference pauses preserved, zero invented pauses and at least 95% of countable sets within one repetition (100% within-one rates are reported alongside). Uncertainty uses 10,000-draw participant-clustered bootstrap 95% confidence intervals (CIs) over the pooled accuracy estimator, resampling all visits of a participant together.

# 4 Continuous full-workout evaluation (RQ1)

| Cohort (pipeline) | Sets found | Extra | Clean gaps | Exact | Within ±1 | Pass |
|---|---|---|---|---|---|---|
| MM-Fit (Heavymatic) | 139/139 | 0 | 134/134 | 120/139 | 137/139 | 5/5 |
| MM-Fit (BiGRU-TCN) | 138/139 | 2 | 132/134 | 121/139 | 136/139 | 3/5 |
| MM-Fit (Energy ctrl) | 65/139 | 94 | 35/134 | — | — | 0/5 |
| RecoFit A (Heavymatic) | 260/310 | 59 | 208/287 | 130/223 | 169/223 | 2/22 |
| RecoFit A (BiGRU-TCN) | 264/310 | 46 | 204/287 | 123/223 | 166/223 | 3/22 |
| RecoFit A (Energy ctrl) | 119/310 | 295 | 37/287 | — | — | 0/22 |
| RecoFit B (Heavymatic) | 137/161 | 24 | 107/151 | 61/112 | 82/112 | 1/10 |
| RecoFit B (BiGRU-TCN) | 145/161 | 17 | 115/151 | 64/112 | 85/112 | 1/10 |
| RecoFit B (Energy ctrl) | 81/161 | 220 | 15/151 | — | — | 0/10 |
| uLift full (Heavymatic)∗ | 1,896/2,394 | 143 | 1,347/2,236 | 1,322/2,394 | 1,540/2,394 | 0/158 |
| uLift full (orig. uLift†) | 2,257/2,394 | 257 | 1,826/2,236 | 737/2,394 | 1,736/2,394 | 0/158 |
| uLift full (Energy ctrl) | 340/2,394 | 82 | 25/2,236 | — | — | 0/158 |

**Table 2.** End-to-end continuous workout performance of Heavymatic (unified default entry point) against a matched neural BiGRU-TCN segmenter (coupled with Stage 2 counting), a training-tuned movement-energy threshold baseline, and our replay composition of the released uLift end-to-end pipeline. Denominators include every reference interval and pause. ∗Heavymatic uLift runs strictly accelerometer-only (`gyr = 0`; pooled within-one 95% CI [59.2%, 69.1%] 1,347/2,236 clean gaps identical under 1-frame and ≥5 s thresholds). †Replay composing released `WorkoutStateClassifierSP` (published Optuna parameters) and `RepetitionCounterAutocorrelation` (`65dc463`; within-one CI [70.3%, 75.0%], exact CI [28.6%, 32.9%]).

Table 2 reveals a striking cross-paradigm convergence. On the five cross-subject MM-Fit workouts, Heavymatic locates all 139 sets with zero extras, preserves all 134 gaps and passes 5/5 workouts (3/5 with every count within one; 0/5 all exact), whereas the matched neural **BiGRU-TCN** segmenter misses one set with two extras (3/5 passes) and the **Energy ctrl** locates only 65/139 with 94 extras (0/5). On variable-count RecoFit A and B, Heavymatic and BiGRU-TCN perform closely—Heavymatic achieves higher counting accuracy and cleaner gaps on RecoFit A (169 vs. 166 within one; 208 vs. 204 clean gaps) while BiGRU-TCN achieves slightly higher set recall and fewer extras (409 vs. 397 sets across A+B; 63 vs. 83 extras)—yet **both** paradigms pass very few complete sessions (8/37 Heavymatic vs. 7/37 BiGRU-TCN; 6/37 Heavymatic at strict 100% within one). Even more tellingly, on the 158 accelerometer-only **uLift** sessions, the authors’ own published Optuna-tuned **original uLift E2E** pipeline achieves higher set recall (94.3% vs. 79.2%) and within-one rate (72.5% vs. 64.3%, paired diff [−13.0 pp, −3.6 pp]) at the cost of 80% more extras (257 vs. 143) and nearly half the exact accuracy (30.8% vs. 55.2%, Heavymatic gain [+18.8 pp, +30.0 pp])—and **likewise passes 0/158 complete sessions**. Full-session boundary and pause fidelity is an unsolved systems bottleneck across GBDT+Viterbi, deep neural sequence and signal-processing pipelines alike.

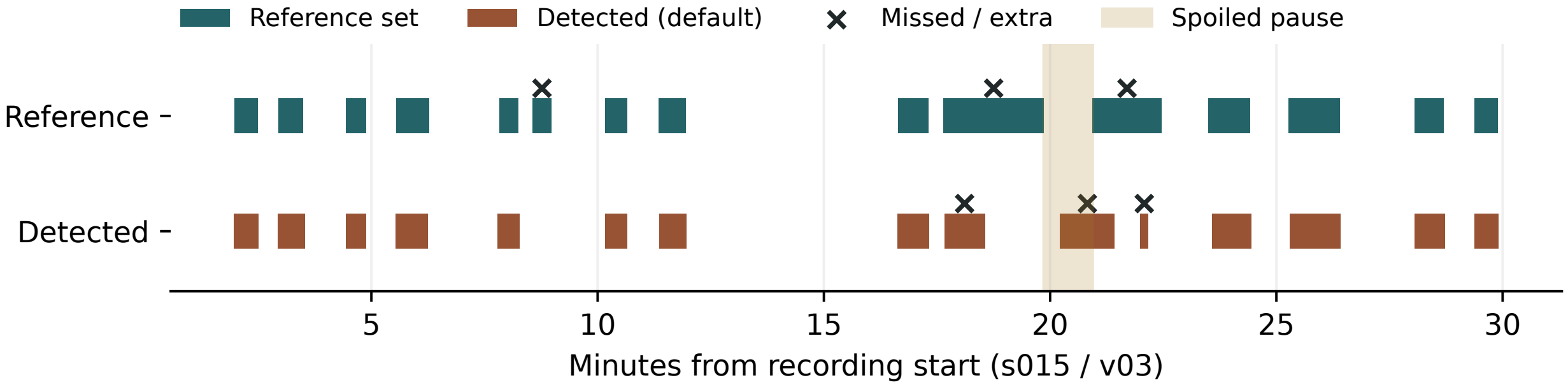

**Figure 3.** Illustrative RecoFit A failure case (`s015 / v03`, default entry point) showing how missed reference sets and short extra detections (× on both tracks) spoil an inter-set pause (shaded gap) even when most sets are counted accurately.

**Overlap, pause sensitivity and compute.** Across IoU thresholds of 0.3, 0.5 and 0.7 on the default entry point, matched sets are 139/139/136 (MM-Fit), 283/260/245 (RecoFit A) and 145/137/130 (RecoFit B). Requiring 1 frame, 1 s or 5 s of shared rest leaves complete-workout passes unchanged across all 37 sessions (8/37 default; 449/572 clean gaps; Supplementary Methods S2 also reports the 9/37 archived variant and seen-subject `w09–w11`). Across five fresh single-threaded Linux runs (AMD Ryzen 7 5700X) on a 2,135-second workout, median model load was 0.403 s and median inference was 1.981 s (peak RSS 259.4–259.6 MiB; 9.47 MB 6-axis + 1.92 MB Acc-only models). On-watch battery and live-timer latency require device measurement.

# 5 Counter comparison across seven public cohorts (RQ2)

| Method (default det. / oracle) | MM-Fit /139 | RecoFit A /223 | RecoFit B /112 | Personal∗ /53 |
|---|---|---|---|---|
| Constant ten | 138 / 138 | 18 / 21 | 10 / 11 | 18 / 18 |
| Training median (17) | 0 / 0 | 13 / 14 | 11 / 11 | 7 / 7 |
| Duration × cadence | 39 / 27 | 31 / 35 | 27 / 30 | 0 / 0 |
| Ridge regression | 38 / 49 | 52 / 49 | 29 / 33 | 15 / 15 |
| Boosted regression | 136 / 134 | 150 / 167 | 78 / 92 | 48 / 48 |
| RecoFit-style peaks | 116 / 121 | 131 / 146 | 70 / 77 | 25 / 25 |
| LEAN-style turns | 94 / 100 | 106 / 123 | 58 / 63 | 39 / 39 |
| 1D-CNN+BiGRU (neural) | 119 / 126 | 138 / 161 | 77 / 93 | 12 / 12 |
| Initial count alone | 115 / 124 | 146 / 163 | 71 / 91 | 50 / 50 |
| Heavymatic | 137 / 138 | 169 / 190 | 82 / 94 | 53 / 53 |

**Table 3.** Within-one counts across competing methods on identical **default-pipeline** detected / reference (oracle) boundaries (full reference denominator). ∗Personal clips (development sanity set) have coinciding windows; Heavymatic reaches 53/53 within one and 46/53 (86.8%) exact. Supplying the archived `v2.4` trimmed active span to cadence, peak and turn controls on Personal clips yields 0/53, 49/53 and 44/53 within one (`revision_results.json`).

Table 3 confirms why MM-Fit alone cannot rank counters: on identical detected MM-Fit intervals, **Constant ten** achieves 138/139 within one (119 exact, MAE 0.151), slightly edging Heavymatic (137/139, 120 exact, MAE 0.151). On variable-count RecoFit A and B, however, **Constant ten** collapses to 18/223 detected (21/223 oracle) and 10/112 detected (11/112 oracle). On identical default detected RecoFit windows (Figure 4), Heavymatic outperforms every competing counter with strictly positive participant-clustered 95% CIs on **both** splits—including **Direct boosted regression** (+8.5 pp [+3.5, +13.8] on A; +3.6 pp [+0.9, +7.2] on B) and the matched raw-waveform **1D-CNN+BiGRU** neural counter (+13.9 pp [+7.5, +19.7] on A; +4.5 pp [+1.0, +6.8] on B; +12.9 pp [+5.8, +18.3] on MM-Fit). Under **oracle** boundaries, gains remain strictly positive on RecoFit A ([+3.9, +16.3] pp vs. Boosted regression) while narrowing on the 5-subject RecoFit B split ([0.0, +4.5] pp; [−2.1, +5.8] pp on MM-Fit). RecoFit- and LEAN-inspired rows implement axis-selection and peak/turn concepts without those authors’ exercise classifiers [1, 3].

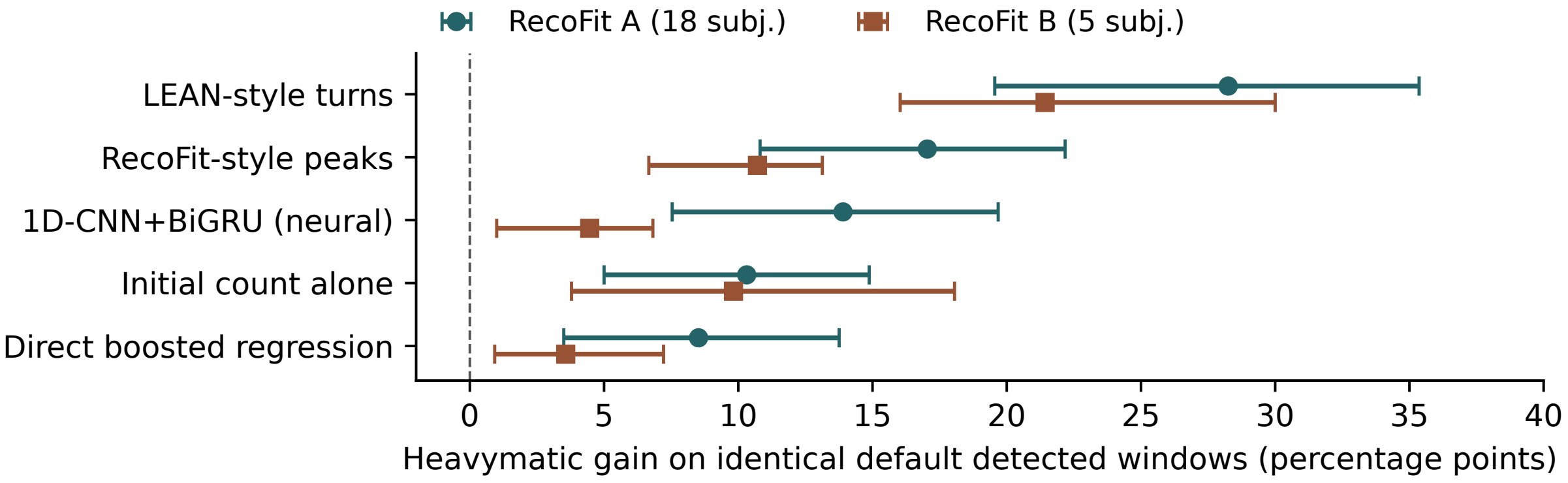

**Figure 4.** Paired participant-clustered 95% CIs for Heavymatic’s within-one accuracy advantage over competing counters—including the matched raw-waveform 1D-CNN+BiGRU neural baseline—on identical **default-pipeline** detected RecoFit A and B windows.

**External transfer (4,009 sets) and zero-touch frozen hold-out (77 sets).** Table 4 and Figure 5 evaluate Heavymatic across four separate external public corpora (188 weight-unseen participants): three retrospective external benchmarks (**BigThree100**, **Soro Fixed**, **uLift**) showing both frozen **First-touch** (`v2.4`) and post-diagnostic **Refined** (`v2.5.1`), plus the untouched **VU Amsterdam Barbell** hold-out evaluated once on frozen `v2.5.1`.

| External benchmark | Subj. / Sets | Const. 10 | Neural CNN-GRU | Best indep. baseline (±1) | First-touch | v2.5.1 ±1 (95% CI) | v2.5.1 Exact |
|---|---|---|---|---|---|---|---|
| BigThree100 (3–41) | 98 / 1,169 | 11.7% | 75.4% | 75.9% · RecoFit peaks | 90.2% | **95.1%** [92.6%, 97.2%] | 76.6% |
| Soro Fixed (2–31) | 50 / 446 | 28.0% | 70.2% | 82.3% · RecoFit peaks∗ | 86.8% | **98.2%** [96.8%, 99.3%] | 74.0% |
| uLift win. (1–20, Acc) | 35 / 2,394 | 80.4% | — (6-ax) | 90.0% · orig. uLift† | 87.6% | **93.7%** [92.0%, 95.1%] | 84.6% |
| VU Barbell‡ (5/10, 12.5 Hz) | 5 / 77 | 42.9% | 44.2% | **87.0%** · RecoFit peaks | — (frozen) | **81.8%** [58.9%, 93.0%] | 66.2% |

**Table 4.** External per-set and known-window evaluation (full reference denominators; zero weight retraining). Top three rows separate frozen **First-touch** (`v2.4`) from post-diagnostic **Refined** (`v2.5.1`). ∗Soro et al. [10] separately report 91.0% ±1 / 74.0% exact with a supervised wrist+ankle 1D-CNN on their own split (literature ref.; Heavymatic uses wrist IMU only). †Original uLift [6] on identical 2,394 windows (CI [88.1%, 91.9%] exact 51.3%; MAE 0.662 all / 0.661 common 2,388 vs. Heavymatic 0.329; the 6 omitted Heavymatic windows are all 1-rep clips `< 1.5 s` where uLift outputs `0`). ‡Zero-touch frozen hold-out evaluated once on unmodified `v2.5.1` (`fcd76c90`).

Showing **First-touch**, **Refined** and the **Zero-touch frozen hold-out** side by side yields three distinct findings. First, even frozen **First-touch** (`v2.4`) decisively beats every **independent** single-wrist baseline on **BigThree100** (90.2% vs. 75.9% RecoFit peaks, 75.4% matched 1D-CNN+BiGRU, 58.5% Boosted regression, 51.4% LEAN turns, 11.7% Constant ten) and on **Soro Fixed** (86.8% vs. 82.3% RecoFit peaks, 78.3% Boosted regression, 70.2% 1D-CNN+BiGRU, 43.9% LEAN turns; note that the internal `v2.5.1` cycle-anchor ablation reaches 96.0% on Soro and 81.7% on BigThree100), while beating original uLift strongly on exact accuracy (79.1% vs. 51.3%) though trailing it on ±1 (87.6% vs. 90.0%) and trailing Soro’s wrist+ankle 1D-CNN literature score (86.8% vs. 91.0%).

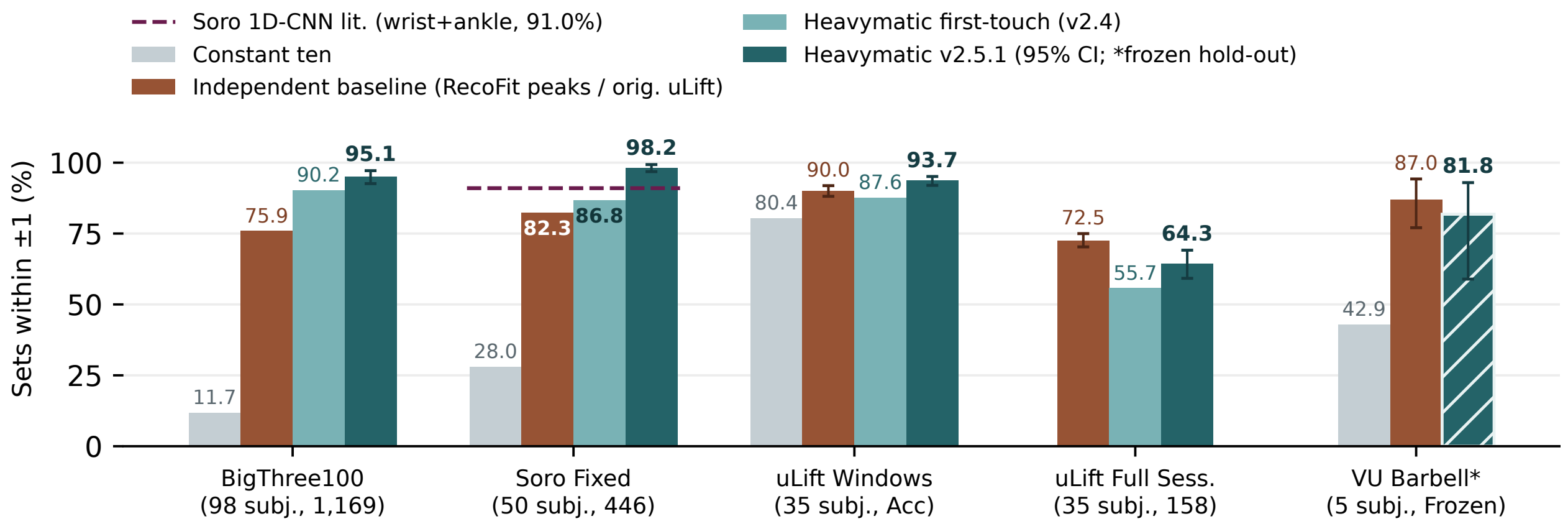

**Figure 5.** Within-one accuracy across all external public corpora (4,086 sets, 188 weight-unseen participants). Solid bars show identical-window replays—except **uLift Full Sess.**, which uses independent end-to-end detections for both original uLift and Heavymatic; the hatched bar marks the zero-touch **VU Barbell** frozen hold-out, and the dashed line marks Soro’s wrist+ankle 1D-CNN literature value (91.0%).

Second, post-diagnostic multi-regime rules (`v2.5.1`) lift within-one accuracy to **95.1%** on BigThree100 (squats 96.4%, bench press 94.6%, deadlifts 94.4%; MAE 0.44; paired gains [+15.5 pp, +23.0 pp] over RecoFit peaks and [+15.8 pp, +23.8 pp] over 1D-CNN+BiGRU), **98.2%** on Soro Fixed (all ten exercises 95.3%–100.0%, exact 74.0%, MAE 0.31; gains [+12.4 pp, +19.7 pp] over RecoFit peaks and [+24.3 pp, +31.8 pp] over 1D-CNN+BiGRU) and **93.7%** on uLift windows—exceeding original uLift by **+3.6 pp within one** ([+1.6 pp, +5.6 pp]) and **+33.3 pp exact** (84.6% vs. 51.3%, [+29.5 pp, +37.3 pp]) while halving MAE on common outputs (0.329 vs. 0.661). On BigThree100 deadlifts, clipped-edge recovery trades exact hits (`256 → 217`) for higher ±1 (`342 → 369`) and 29% lower absolute error (`359 → 256`; 129 of 152 non-exact ±1 deadlifts are `+1` boundary overcounts). Because 75.9% of uLift sets equal ten, Constant ten reaches 75.9% exact—above original uLift’s 51.3% due to autocorrelation rounding variance—leaving Heavymatic +8.7 pp above Constant ten on exact counts.

Third, on the untouched VU Amsterdam Barbell zero-touch frozen hold-out (`12.5 Hz` acc / `25 Hz` gyr, 4× below training rate; 57% protocol-nominal 5-rep heavy sets), frozen `v2.5.1` reaches **81.8%** ±1 (66.2% exact, MAE 1.26; 100% exact on rows, 89.5% bench, 81.8% deadlift, 73.3% squat, 70.0% OHP), strongly outperforming every learned baseline—1D-CNN+BiGRU (`44.2%`, paired gain [+8.0 pp, +55.3 pp]), Boosted regression (`41.6%`) and LEAN turns (`49.4%`)—while honestly trailing bandpass **RecoFit-style peaks** on ±1 (`87.0%`, CI [77.1%, 94.3%], identical 66.2% exact, MAE 0.55), likely because 12.5 Hz upsampling induces occasional `2×` overcounts on slow overhead presses and squats. Across the four primary cohorts, oracle-boundary MAE / MAPE are 0.17 / 1.7% (MM-Fit), 1.52 / 6.5% (RecoFit A), 0.99 / 6.9% (RecoFit B) and 0.13 / 1.2% (Personal).

# 6 Component ablations, error sources and sensing limits (RQ3)

**Stage 1 decoding & gyroscope ablation.** Table 5 isolates each coarse Stage 1 component across all 37 continuous 6-axis workouts (`610` reference sets, `572` pauses, `474` countable sets) using the identical Stage 2 counter. Raw 2 Hz GBDT thresholding severely over-fragments sessions (`752` extras, `0/37` passes). Adding temporal context and two-state Viterbi decoding cuts extras by 89% (`752 → 83`) and lifts passes to `5/37`; learned merge and verification reach the fewest extras (`71`) and peak clean pauses (`464/572`, `6/37` passes). Adding cooldown-tail trimming and rhythm edge snapping lifts MM-Fit to `5/5` passes and yields the highest end-to-end counting accuracy (`388/474 = 81.9%`, `8/37` passes), while trading 10 RecoFit A matches (`270 → 260`) where shorter trimmed intervals dip below IoU 0.5. Removing the gyroscope (`gyr = 0`) on the exact same 37 recordings doubles extras (`83 → 162`), drops within-one counting by `−17.8 pp` (`81.9% → 64.1%`) and collapses complete-workout passes from `8/37` to `0/37`.

| Stage 1 configuration (37 sessions) | Sets found | Extra | Clean gaps | Within ±1 | Pass (MM/A/B) |
|---|---|---|---|---|---|
| Stage 1A GBDT threshold only | 511/610 (83.8%) | 752 | 341/572 (59.6%) | 361/474 (76.2%) | 0/37 (0/0/0) |
| + Stage 1B + 2-state Viterbi | 547/610 (89.7%) | 83 | 460/572 (80.4%) | 382/474 (80.6%) | 5/37 (2/2/1) |
| + Learned merge & verify | 547/610 (89.7%) | 71 | 464/572 (81.1%) | 382/474 (80.6%) | 6/37 (2/3/1) |
| + Cooldown-tail trim | 537/610 (88.0%) | 81 | 450/572 (78.7%) | 383/474 (80.8%) | 6/37 (3/2/1) |
| + Rhythm edge snap (Full default) | 536/610 (87.9%) | 83 | 449/572 (78.5%) | 388/474 (81.9%) | 8/37 (5/2/1) |
| Acc-only Stage 1 (`gyr = 0`) | 496/610 (81.3%) | 162 | 398/572 (69.6%) | 304/474 (64.1%) | 0/37 (0/0/0) |

**Table 5.** Coarse Stage 1 component and gyroscope ablation across all 37 continuous 6-axis workouts (`610` sets, `572` pauses, `474` countable sets), scored with the identical Stage 2 counter.

**uLift 2×2 factor isolation (Acc-only model vs. BLE gap masking).** Table 6 isolates the two post-diagnostic `v2.5.1` Stage 1 additions across all 158 accelerometer-only uLift sessions (`2,394` sets). The accelerometer-only Stage 1A model (trained strictly on MM-Fit/RecoFit training data) accounts for 86.2% of the total recall gain (`+194 / +225` sets, `+8.1 pp`) and 84.1% of the clean-gap gain (`+269 / +320` gaps, `+12.0 pp`), while widening the Bluetooth dropout mask from `0.25 s` to `1.50 s` acts subadditively on false-positive extras (`−71` with 6-axis vs. `−42` with Acc-only; `234 → 163` and `185 → 143`).

| uLift factor (158 sessions, `gyr = 0`) | Sets found | Extra | Clean gaps |
|---|---|---|---|
| Controlled 6-axis Stage 1 + 0.25 s gap (`v2.5` code) | 1,671/2,394 (69.8%) | 234 | 1,027/2,236 (45.9%) |
| + 1.50 s BLE-jitter gap mask only | 1,693/2,394 (70.7%) | 163 | 1,073/2,236 (48.0%) |
| + Acc-only Stage 1A model only (0.25 s gap) | 1,865/2,394 (77.9%) | 185 | 1,296/2,236 (58.0%) |
| + Both combined (`v2.5.1` default) | 1,896/2,394 (79.2%) | 143 | 1,347/2,236 (60.2%) |

**Table 6.** 2×2 factorial isolation of the training-split Acc-only Stage 1A model versus 1.50 s Bluetooth dropout gap tolerance across all 158 continuous uLift sessions (`0/158` full passes in all four cells). Row 1 runs 6-axis Stage 1 + 0.25 s gap under `v2.5` code for a controlled factorial baseline (archived `v2.4` commit `b152e9c6` scored 1,678 sets, 246 extras, 1,030 clean gaps).

**Boundary decomposition, alternating arms, zero-rest circuits and negative ablation.** On RecoFit A (default), supplying reference boundaries adds +21 within-one sets (169 to 190/223: +15 missed, +9 matched gained, −3 lost; RecoFit B: 82 to 94/112 = +8 +5 −1), leaving 33/223 oracle errors driven mainly by inconsistent `1× vs. 2×` conventions and contralateral exercises. On 13 MM-Fit biceps-curl oracle sets, both signal-processing baselines undercount by approximately five reps (0/13) while Heavymatic scores 12/13 (MAE 0.46); however, **Constant ten** also scores 12/13 (MAE 0.23), so MM-Fit curls illustrate signal-processing half-counting rather than uniquely verifying learned `2×` generalization. On unsegmented **Soro Free** zero-rest CrossFit circuits, consecutive exercises merge (21/49 nominal-ten and 16/117 ascending short sets emitted). Finally, in a diagnostic 5-fold participant-grouped CV residual-adjustment test (`-1 / 0 / +1` logistic adjuster over the 28 evaluation participants, 492 candidate rows across 527 sets, Supplementary Methods S4.7), appending a synthetic single-watch 1D elbow-hinge coordinate left within-one accuracy unchanged (`436/527`) with up to one fewer exact hit (`355 → 354/527`) while worsening out-of-fold log-loss (`0.822 → 0.834–0.854`), and is inapplicable to translational barbell lifts or accelerometer-only streams.

# 7 Related literature and commercial comparability

| Study / System | Sensor | Task scope | Exercise label? | Session pass? | Cross-corpus transfer |
| --- | --- | --- | --- | --- | --- |
| RecoFit [1] | Forearm 6-ax | Cont. + count | Yes (trained) | No | Single corpus (160 sets) |
| MM-Fit [2] | Watch+multi | Cont. + count | Yes (trained) | No | Single corpus (616 sets) |
| LEAN [3] | Apple Watch | Real-time count | Yes (trained) | No | Single corpus |
| Soro et al. [10] | Wrist+ankle | Paced + free | Yes (1D-CNN) | No | Single corpus (CrossFit) |
| uLift [6] | Wrist Acc | Cont. + count | No (autocorr) | No | Single corpus (uLift) |
| BigThree100 [13] | Wrist 6-ax | Pre-seg. lifts | Dataset only | No | Benchmark release |
| **Heavymatic (ours)** | 1 wrist/arm | Cont. + count | **No** | **Yes (strict)** | **7 public corpora (215 subj.)** |

**Table 7.** Structural positioning against prior wearable strength-tracking studies. Published single-corpus headline figures differ in sensor count, exercise priors and boundary rules (RecoFit: 97% oracle / 93% auto [1, Table 5]; MM-Fit: 96.3–96.6% [2, Tables 7–8]; Soro: 91% ±1 wrist+ankle [10]), motivating our matched-interval and end-to-end comparisons in Tables 2–4.

Beyond the strength-tracking systems in Table 7, Chang et al. [4], Mortazavi et al. [8], MiLift [9] and ExerSense [5] addressed free-weight tracking, axis selection, energy-efficient segmentation and placement robustness, while broader wearable HAR architectures such as DeepConvLSTM [7] and large-scale self-supervised encoders [14] motivate our matched neural BiGRU-TCN and 1D-CNN+BiGRU baselines.

**Commercial watch comparability.** Controlled offline replay is feasible for one historical Wear OS app (Gym Watch 0.2.5; Supplementary Methods S3), whereas current closed consumer watch ecosystems do not expose documented host-callable raw-IMU interfaces for unattended continuous set-boundary and count inference, and peer-reviewed commercial evaluations focus on prescribed-lift protocols rather than full-session extra-set and pause fidelity [11, 12]. Consequently, this report scopes its claims strictly to public inertial benchmarks and matched open/neural baselines; head-to-head commercial watch comparison requires a separate paired on-wrist study with blinded video adjudication (Supplementary Methods S3 and the paired-device protocol).

# 8 Conclusion

Across seven public evaluation cohorts (six datasets) totaling 4,560 countable sets from 215 weight-unseen participants (plus 53 personal sanity clips), Heavymatic achieves strong, class-agnostic variable-count repetition accuracy from a single offline wrist or forearm IMU—outperforming a matched raw-waveform 1D-CNN+BiGRU counter with strictly positive 95% CIs on every 6-axis public cohort on default detected or external windows (including 81.8% vs. 44.2% on the untouched 12.5 Hz VU Barbell zero-touch hold-out), exceeding original uLift on identical accelerometer-only windows after post-diagnostic refinement (93.7% vs. 90.0% ±1; 84.6% vs. 51.3% exact; 87.6% / 79.1% frozen first-touch) and passing 5/5 MM-Fit sessions. At the same time, evaluating strict complete-session passes reveals that unattended continuous logging remains largely unsolved across **every** tested paradigm—8/37 for Heavymatic and 7/37 for a matched BiGRU-TCN segmenter on 6-axis workouts, and 0/158 for both Heavymatic and our replay of the published uLift pipeline on accelerometer-only sessions. Stage 1 ablations confirm that Viterbi decoding, merge/verify and gyroscope sensing drive most full-session fidelity, while future journal work should focus on continuous multi-person prospective capture, on-device embedded profiling and paired-wrist video validation.

## Supplementary evidence and reproducibility

Supplementary Methods S1–S7 (`supplementary-methods.pdf`) report archived vs. default paths (S1), pause sensitivity and `w09–w11` checks (S2), the Gym Watch 0.2.5 replay and commercial audit (S3), per-exercise breakdowns, sample construction, VU Barbell hold-out, neural baselines and 1D arm ablation (S4), archival files (S5), and prospective/paired-device protocols (S6–S7). Companion artifacts (`scoring-companion.zip`, SHA-256 `db987cf69652c993a898e70dced403b074be0fcae965375c4a47bbacd49c79f5`; `10.5281/zenodo.24723671`) bundle `scorecard_template.jsonl` and `default_scorecard_template.jsonl` (MM-Fit labels stripped per license, restored locally via `python3 scoring_companion.py restore /path/to/mm-fit.zip`), `external_subject_receipts.json`, `imwut_experiments.json` and `verify_results.py --bootstrap`, independently verifying every historic, external, neural, uLift E2E and VU Barbell total and 10,000-draw participant-clustered 95% CI from restored scorecards and per-subject receipts (raw-signal inference, neural Stage 1 and Stage 1 / factorial ablations are stored as aggregate receipts). Fitted weights, personal signals and third-party binaries remain private. Dimitri Werwein is affiliated with nited.AI, which develops Heavymatic, contributed the personal sanity clips and holds a commercial interest in the system. AI assistants contributed to software, analysis and drafting.